\documentclass[american]{article}
\usepackage[T1]{fontenc}
\usepackage[utf8]{inputenc}
\usepackage{lmodern}
\usepackage{booktabs}
\usepackage{amsmath,amssymb,amsthm}
\usepackage{babel}
\usepackage[hmargin=1.2in,vmargin=1.15in]{geometry}
\usepackage[round,authoryear]{natbib}
\usepackage[hidelinks]{hyperref}
\hypersetup{pdftitle={On Instrument Selection Under Heterogeneity},pdfauthor={Ben Deaner}}

\newtheorem{theorem}{Theorem}[section]
\providecommand{\doi}[1]{\href{https://doi.org/#1}{\nolinkurl{doi:#1}}}

\newcommand{\indep}{\perp \!\!\! \perp}

\begin{document}

\title{On Instrument Selection Under Heterogeneity}
\author{Ben Deaner\\[0.3em]\normalsize  University College London}
\maketitle

\begin{abstract}
A number of methods are designed to select valid instruments and estimate causal quantities when an unknown, but sufficiently large, subset of available instruments are valid. These include plurality voting, the median of IV estimates, and Lasso-based approaches. These methods are usually motivated by models in which causal effects are homogeneous, which raises the question of whether these methods still estimate meaningful causal quantities when causal effects differ between individuals. We fill this gap by providing a number of positive and negative results. We show that plurality-vote approaches and the Lasso method of \citet{kang2016} can fail to recover positively weighted averages of causal effects even when a strict majority of instruments are valid and satisfy first-stage monotonicity. However, we establish that the median of IV estimates of \citet{han2008} and (with some caveats) the adaptive Lasso method of \citet{windmeijer2019} recover positively weighted averages of causal effects when a strict majority of IVs are valid (perhaps after partialling out the other instruments) and monotone. The methods that do estimate positively weighted average effects may nonetheless fail to select valid instruments when effects are heterogeneous.

\noindent\rule{0pt}{2\baselineskip}
\end{abstract}

Consider the problem of identifying and estimating the causal effects
of a scalar treatment $X_{i}$ on an outcome $Y_{i}$. Instrumental
Variables (IV) methods provide a means to recover causal contrasts
in settings in which $X_{i}$ and $Y_{i}$ are confounded (share one
or more unobserved common causes). IV approaches make use of an additional
covariate (or vector of covariates) $Z_{i}$, whose value is determined
prior to treatment, and which acts as an `instrument' for $X_{i}$.
For $Z_{i}$ to be a `valid' instrument, it must be `relevant' (correlated
with $X_{i}$), be unconfounded with the outcome, and affect
$Y_{i}$ only through $X_{i}$. The latter two requirements, together referred to as `exogeneity', 
are usually treated as a priori assumptions and can
be difficult to defend in practice (see, e.g., \citet{conley2012} for discussion).

In modern data-rich settings, researchers may have available a set
of candidate scalar instruments $\{Z_{k,i}\}_{k=1}^{K}$. For example,
in studies that use Mendelian randomization, genetic variants that are correlated with treatment are candidate instruments, and there may be many such variants (see e.g., \citet{daveysmith2003} and \citet{bowden2016}). Making a strong case for the validity of all of these $K$ instruments, or of a known subset, may be difficult. As
such, a strand of the literature aims to identify causal effects assuming
that an unknown but sufficiently large subset of the $K$ available instruments
is valid (see \citet{kang2025} for a recent survey). This literature typically assumes that causal effects are homogeneous: that is, the causal effect of treatment does not vary between individuals. Homogeneity of causal effects
is helpful because it ensures that, loosely speaking, whichever of
the valid instruments is used, the population IV coefficient is the same,
and equal to the causal effect. The coefficients corresponding
to invalid instruments may differ from this common value. This motivates a range of methods, for example
plurality vote, which takes as the causal estimate the value on which the
greatest share of the instruments agree (up to sampling noise) as well as the approach of  \citet{han2008} which uses the median of IV estimates, and Lasso-based approaches (\citet{kang2016}, \citet{windmeijer2019}). These approaches can be used not only to estimate the causal quantity but also to select valid instruments from the full set of candidate instruments.

If causal effects are heterogeneous, different valid instruments may identify
different effects. Under an appropriate first-stage monotonicity condition,
the population IV coefficient for a single valid instrument identifies a positively weighted average
of causal effects, where the weights depend on the relationship between
the instrument and treatment \citep{imbensangrist1994}. Positively weighted averages of causal effects have the desirable property of retaining correct sign: if all individual treatment effects are positive (negative), then a positively weighted average of these effects must be positive (negative).

In this paper, we explore whether existing IV-selection estimators
recover positively weighted averages of causal effects when these
causal effects are heterogeneous. First we consider the median of
IV estimates approach of \citet{han2008}. We show that this method
indeed recovers a positively weighted average of causal effects when
a strict majority of the IVs are valid and satisfy first-stage monotonicity.
We consider the thresholding and plurality voting approach of \citet{guo2018} and show it can fail to recover a weighted average of causal
effects under parameter heterogeneity, as illustrated by a worked example in Section~\ref{sec:examples}.

In more recent years, approaches based on Lasso have been proposed
by \citet{kang2016} and \citet{windmeijer2019}. \citet{kang2016} use an
$\ell_1$ penalty, and \citet{windmeijer2019} use a weighted $\ell_1$ penalty where the weights depend on a pilot estimate of the median of population IV coefficients.
 The weighting is motivated
by the observation that if the instruments have different strengths,
then Lasso selection can be inconsistent due to a failure of the `irrepresentable
condition' of \citet{zhaoyu2006}. \citet{fanwu2024} extend these approaches to allow for the presence of some irrelevant instruments and allow for growing-dimensions. We characterize the probability
limits of the Lasso causal effect estimates when causal effects are heterogeneous.
When the unweighted $\ell_1$ penalty is used, the estimates approach a set
of weighted medians of population IV coefficients. For the adaptive Lasso approach of \citet{windmeijer2019}, our results depend on the behaviour of the pilot median estimator used in the weighted penalty. If the number of candidate instruments is odd, then the pilot estimate converges to the unique median under weak conditions, and in this case the estimate of \citet{windmeijer2019} also converges to the median. However, if the number of candidate instruments is even, any number between the two central order statistics is a median, and the median is unique only when they coincide. If the pilot converges to one of these order statistics, then the estimate of \citet{windmeijer2019} also converges in probability to this order statistic and thus to a weighted average of causal effects when a strict majority of the partial IV coefficients have this interpretation. However, if one uses the midpoint of the two order statistics (as suggested by \citet{windmeijer2019}) then the estimator is not guaranteed to converge in probability to a weighted average of causal effects. Section~\ref{sec:examples}
gives an example in which both ordinary Lasso and adaptive Lasso with this
midpoint pilot converge to a value below every individual causal effect.

We also provide results on the selection of valid instruments. We note that, under parameter heterogeneity and when a strict majority of IVs are valid and monotone, it may be the case that no median of the IV coefficients corresponds to a valid instrument, despite each median being a weighted average of causal effects. This contrasts with the case of homogeneous effects. For the adaptive Lasso, we show that when the pilot median estimator converges to a central order statistic, the method selects those instruments whose partial IV coefficients are equal to that order statistic (they are selected in the sense that the coefficients on those instruments converge to zero). However, these instruments need not be valid.

The observation that different valid instruments can yield different population IV
coefficients under heterogeneous effects is a familiar concern in interpreting
tests of overidentifying restrictions. \citet[Section~4.4]{apfel2024} notes
that this may undermine Lasso-based instrument selection. Some alternative IV
selection methods account for heterogeneous effects by imposing additional
structure. For example, \citet{apfelgrouped} group values of a discrete
instrument by their treatment probabilities. They assume that the valid
values form the largest subgroup with a common mean outcome within each
group, and compare the selected subgroups across different treatment
probabilities to identify local average treatment effects. This approach is extended by \citet{bia2026} to settings with non-mutually exclusive instruments, that is, in which one individual may be impacted by multiple instruments.

\section{Median and Plurality Vote Approaches}\label{sec:median}

Let $Y_{i}$ be a scalar outcome and $X_{i}$ a scalar treatment.
For simplicity, we suppose these are related by a linear model
\begin{equation}
Y_{i}=\beta_{i}X_{i}+u_{i},\label{eq:linmod}
\end{equation}
where $u_{i}$ is an unobserved scalar residual. In the above, the
individual-specific coefficient $\beta_{i}$ is understood to have
some causal interpretation. For example, suppose $X_{i}$ is binary,
$Y_{i}(x)$ is the potential outcome of individual $i$ under counterfactual
treatment level $x$, and $Y_{i}=Y_{i}(X_{i})$ (a condition sometimes
known as `causal consistency'). Then we may let $\beta_{i}=Y_{i}(1)-Y_{i}(0)$
and $u_{i}=Y_{i}(0)$. As we discuss later in this section, our analysis
extends straightforwardly to non-linear and nonparametric causal
models. If $\beta_{i}$ varies between individuals then the
causal effect of $X_{i}$ on $Y_{i}$ is `heterogeneous'.

In addition to $Y_{i}$ and $X_{i}$, we observe $K$ scalar instruments
$Z_{1,i},Z_{2,i},...,Z_{K,i}$. Define the population IV coefficients obtained using each instrument separately by
\[
s_{k}:=\frac{\operatorname{Cov}(Y_{i},Z_{k,i})}{\operatorname{Cov}(X_{i},Z_{k,i})},\,k=1,...,K,
\]
where throughout we assume that the moments used exist and $\operatorname{Cov}(X_{i},Z_{k,i})\neq0$. We let $s_{(m)}$
be the $m$-th smallest of these coefficients, counting ties with multiplicity.
A `central order statistic' is the middle coefficient in this ordering when $K$ is odd, or either of the two middle coefficients when $K$ is even.

The key challenge is that only a subset of the $K$ available instruments
may be exogenous, so some of the IV coefficients $s_k$ may lack a causal interpretation.  \citet{han2008}, assuming homogeneous causal effects $\beta_{i}=\beta$, demonstrates
that if strictly more than half of the instruments are exogenous,
in the sense that $\operatorname{Cov}(Z_{k,i},u_{i})=0$, then any median of the
coefficients $\{s_{k}\}_{k=1}^{K}$ is equal to $\beta$. This extends immediately 
to cases with heterogeneity under the strong additional condition
that for each valid instrument $Z_{k,i}$, the heterogeneous coefficients
$\beta_{i}$ are mean-independent of both $X_{i}$ and $Z_{k,i}$,
formally $E[\beta_{i}|X_{i},Z_{k,i}]=E[\beta_{i}]$.\footnote{In this case one can rewrite \eqref{eq:linmod} as
\[
Y_{i}=E[\beta_{i}]X_{i}+\tilde{u}_{k,i},\,\tilde{u}_{k,i}=(\beta_{i}-E[\beta_{i}])X_{i}+u_{i},
\]
and it is straightforward to show that $\operatorname{Cov}(Z_{k,i},u_{i})=0$ and
$E[\beta_{i}|X_{i},Z_{k,i}]=E[\beta_{i}]$ imply $\operatorname{Cov}(Z_{k,i},\tilde{u}_{k,i})=0$.
Thus we can apply the analysis of \citet{han2008} with $E[\beta_{i}]$ replacing
$\beta$.}

The assumption that causal effects are homogeneous or mean independent
of treatments may be excessively strong, and much work on instrumental
variables estimation analyzes the behavior of IV estimates when effects
are heterogeneous and statistically associated with treatment (for example, \citet{imbensangrist1994} and \citet{angristimbens1995}). In these settings, a single valid instrument can recover a positively
weighted average of causal effects under a suitable monotonicity condition. As such, we assume that strictly
more than half of the available instruments satisfy conditions that
are strong enough to ensure that $s_{k}$ is equal to a positively weighted average of causal effects  
for these instruments, and then examine whether a median of $\{s_{k}\}_{k=1}^{K}$
recovers a positively weighted average in this case.

Our result for the median applies so long as strictly more than half
of the IV coefficients $\{s_{k}\}_{k=1}^{K}$ are positively weighted averages
of causal effects. As such, we can accommodate any notion of instrumental
validity and monotonicity sufficient to ensure that an IV coefficient
is a positively weighted average of causal effects. For concreteness,
we adopt the notion of instrumental validity defined below. First,
consider a linear model for the relationship between an instrument
$Z_{k,i}$ and $X_{i}$ of the form
\[
X_{i}=\pi_{k,i}Z_{k,i}+\epsilon_{k,i},
\]
where $\epsilon_{k,i}$ is an unobserved residual and $\pi_{k,i}$
is an individual-specific coefficient. We say that instrument $k$ is
valid if and only if $\operatorname{Cov}(Z_{k,i},u_i)=0$ and
$Z_{k,i}\indep(\beta_i,\pi_{k,i},\epsilon_{k,i})$. We say that $Z_{k,i}$ satisfies monotonicity
if either $E[\pi_{k,i}\mid\beta_i]\geq0$ almost surely or
$E[\pi_{k,i}\mid\beta_i]\leq0$ almost surely. Monotonicity follows
from the stronger condition that $\pi_{k,i}\geq0$ almost surely or
$\pi_{k,i}\leq0$ almost surely.\footnote{This stronger condition is commonly referred to as `monotonicity' in the IV literature. The weaker version of monotonicity that we employ here is also discussed in, for example, \citet{dechaisemartin2017}.} We let $\mathcal V$ denote the indices
of instruments that are valid and satisfy monotonicity.%
\footnote{If we had instead written down a shared first stage
$X_i=\sum_{l=1}^K\pi_{l,i}Z_{l,i}+\epsilon_i$, a sufficient
independence condition for instrument $k$ would be that $Z_{k,i}$ is
independent of the vector consisting of $\beta_i$, $\epsilon_i$,
$(\pi_{l,i})_{l=1}^K$ and $(Z_{l,i})_{l\ne k}$. Residualizing an instrument against the others,
as in Section~\ref{sec:lasso}, may make this assumption more credible.}

For each $k\in\mathcal V$, $s_k$ is a positively weighted average of causal effects, and in particular,
\begin{equation}
s_k=E[w_{k,i}\beta_i],\qquad
w_{k,i}=\frac{E[\pi_{k,i}\mid\beta_i]}{E[\pi_{k,i}]},\qquad
w_{k,i}\geq0\ \text{a.s.},\qquad E[w_{k,i}]=1.\label{eq:LATE}
\end{equation}
Throughout, a \emph{positively weighted average} means an average
with nonnegative weights whose expectation is one. Individuals can
therefore receive zero weight. We refer to $s_k$ for a valid monotone instrument as the local average treatment effect (LATE) for that instrument. The binary-treatment LATE result of
\citet{imbensangrist1994} is a special case.

\begin{theorem}[Median IV Recovers a Positively Weighted Average Causal Effect]\label{thm:median}
Suppose strictly more than half of the $K$ instruments are valid and
satisfy monotonicity. Let $s_{\mathrm{med}}$ be any median of the $K$
IV coefficients, that is, any point of
$[s_{(\lceil K/2\rceil)},s_{(\lfloor K/2\rfloor+1)}]$.
Then there are nonnegative weights $w_i$ with $E[w_i]=1$ such that
\[
s_{\mathrm{med}}=E[w_i\beta_i],
\]
and in fact $s_{\mathrm{med}}$ is a positively weighted average of LATEs for some of the valid and monotone IVs.
\end{theorem}

The proof of Theorem 1.1 establishes that there are valid and monotone instruments $Z_{l,i}$ and $Z_{m,i}$ such that $s_l\leq s_{\mathrm{med}}\leq s_m$. Therefore, $s_{\mathrm{med}}$ can be written as a positively weighted average of the LATEs $s_l$ and $s_m$. The result then follows because a  positively weighted average of positively weighted averages is itself a positively weighted average. Theorem A.1 in the appendix extends the argument to weighted medians with the condition that strictly more than half the IVs are in $\mathcal{V}$ replaced by the condition that the weight on the IVs in $\mathcal{V}$ is strictly greater than half, similar to \citet{bowden2016}.  

Consider the case of odd $K$, so that the unique median
$s_{\mathrm{med}}=s_{((K+1)/2)}$ corresponds to some instrument
$k^*$. While $s_{\mathrm{med}}$ is guaranteed to be a positively
weighted average, under heterogeneous effects, the corresponding instrument $k^*$ need not be valid. To see how this could be the case, consider the case of $K=3$ and suppose $s_1< s_2 < s_3$. Under heterogeneous causal effects, IV coefficients for valid monotone instruments can disagree, and so it may be that both $Z_{1,i}$ and $Z_{3,i}$ are valid and monotone despite $s_1<s_3$. Assume this is indeed the case. Even if $Z_{2,i}$ is not exogenous, the median $s_2$ is a weighted average of the LATEs $s_1$ and $s_3$. This is ruled out in the homogeneous case, in which the coefficients corresponding to valid IVs are all  equal to the same common causal effect.

The argument in the proof of Theorem~\ref{thm:median} generalizes to
any collection of estimands of which strictly more than half are
positively weighted averages of the same underlying causal effects.
It thus extends to nonseparable nonparametric IV models in which a
population IV coefficient has a weighted average derivative interpretation
under suitable validity and first-stage monotonicity assumptions
\citep{angristgraddyimbens2000}.

A plurality vote can fail to recover a positively weighted
average even when a strict majority of instruments are valid and satisfy
monotonicity. Under heterogeneity, valid instruments can yield
different IV coefficients and invalid instruments may happen to correspond to identical or very similar coefficients. Section~\ref{sec:examples} gives a worked example that demonstrates this.

When only a lower bound $L\leq \lfloor K/2\rfloor$ is known on the
number of instruments that are valid and satisfy monotonicity, one can still
construct a set that contains a weighted average of causal effects.

\begin{theorem}[Set Estimand with a Lower Bound on the Number of Valid, Monotone IVs]\label{thm:set}
Suppose at least $L$ instruments are valid and satisfy monotonicity,
where $1\leq L\leq\lfloor K/2\rfloor$. The interval
$[s_{(L)},s_{(K-L+1)}]$ contains a positively weighted average of
causal effects.
\end{theorem}

Finally, we provide a converse to Theorem 1.1. The converse states that given some population IV coefficients $\{s_k\}_{k=1}^K$ and a particular corresponding  distribution of observables, then for any $s\notin[s_{(\lceil K/2\rceil)},s_{(\lfloor K/2\rfloor+1)}]$ there is a model consistent with $\{s_k\}_{k=1}^K$ and the distribution of observables in which a strict majority of the instruments are valid and monotone and $s$ is not a weighted average of causal effects. In short, under the assumption that a strict majority of  instruments are valid and monotone, the medians are precisely the values guaranteed to be positively weighted averages of causal effects.

\begin{theorem}[Converse to Theorem~\ref{thm:median}]\label{thm:converse}
For any population IV coefficients $s_1,\ldots,s_K$, there exists a compatible joint distribution
of $(Y_i,X_i,Z_{1,i},\ldots,Z_{K,i})$ such that, for each
\[
    s\notin [s_{(\lceil K/2\rceil)},s_{(\lfloor K/2\rfloor+1)}],
\]
there is a model generating that distribution in which a strict majority of the instruments are
valid and monotone, and either $s<\beta_i$ almost surely or $s>\beta_i$ almost surely.
\end{theorem}

\section{Lasso Approaches}\label{sec:lasso}

We now turn to the Lasso-based approaches of \citet{kang2016} and \citet{windmeijer2019}.
Collect the instruments into a vector $Z_{i}:=(Z_{1,i},Z_{2,i},...,Z_{K,i})'$.
Define $Q:=E[Z_{i}Z_{i}']-E[Z_{i}]E[Z_{i}]'$, which we assume is
non-singular, $\Gamma:=Q^{-1}\big(E[Z_{i}Y_{i}]-E[Z_{i}]E[Y_{i}]\big)$,
$\gamma:=Q^{-1}\big(E[Z_{i}X_{i}]-E[Z_{i}]E[X_{i}]\big)$. $\hat{Q}$,
$\hat{\Gamma}$, and $\hat{\gamma}$ are constructed by replacing
expectations with sample means in the definitions of $Q$, $\Gamma$,
and $\gamma$, respectively. Let $\Gamma_{k}$ and $\gamma_{k}$ denote
the $k$-th components of the vectors $\Gamma$ and $\gamma$ respectively,
and similarly for $\hat{\Gamma}_{k}$, $\hat{\gamma}_{k}$, and other
vectors.
Write $Z_i^c=Z_i-E[Z_i]$. For $k=1,\ldots,K$ suppose $\gamma_k\ne0$
and define $r_k=\Gamma_k/\gamma_k$, the population IV coefficient obtained
using instrument $k$ after partialling out the other instruments. We refer
to the $r_k$ as the partial IV coefficients.

The scalar instruments corresponding to these coefficients are the components
of $\tilde{Z}_i:=Q^{-1}Z_i^c$. Indeed, let $R_{k,i}$ be the residual from projecting
$Z_{k,i}$ linearly on an intercept and the other instruments. The
Frisch--Waugh--Lovell identity gives $\tilde{Z}_{k,i}=R_{k,i}/E[R_{k,i}^2]$ and
\[
 r_k=\frac{E[\tilde{Z}_{k,i}Y_i]}{E[\tilde{Z}_{k,i}X_i]}
    =\frac{E[R_{k,i}Y_i]}{E[R_{k,i}X_i]}.
\]
With correlated instruments the marginal IV coefficients $s_k$ of
Section~\ref{sec:median} can differ from the partial IV coefficients $r_k$.

If $\tilde{Z}_{k,i}$ satisfies the validity and monotonicity conditions of
Section~\ref{sec:median}, then $r_k=E[w_{k,i}\beta_i]$ for nonnegative
weights of mean one. In this section, if  $\tilde{Z}_{k,i}$ is valid and monotone, we will simply describe ${Z}_{k,i}$ as valid and monotone, leaving it implicit that this may only be true after the other instruments are partialled out. The arguments below continue to hold if the validity and monotonicity requirements are replaced with any assumption that is sufficient to ensure $r_k$ is a positively weighted average of causal effects. By
Theorem~\ref{thm:median}, if strictly more than half of these
coefficients have this representation, then every median of the $r_k$s is likewise a positively weighted average of causal effects.

If effects are homogeneous, then Lasso approaches can be motivated
as follows. Let $\beta$ be the homogeneous causal effect, consider the residual
$u_i$ in \eqref{eq:linmod}, and define $a:=E[\tilde{Z}_i u_i]=\Gamma-\gamma\beta$.
Setting $e_i=u_i-(Z_i^c)'a$ gives
\begin{equation}
  Y_i=X_i\beta+(Z_i^c)'a+e_i,\qquad E[Z_i^c e_i]=0.
  \label{eq:sparse}
\end{equation}
The vector $a$ contains the coefficients on the original centered
instruments. Exogeneity of $\tilde{Z}_{k,i}$ gives $a_k=0$.
Lasso-type methods may then be used to find zeros in the vector
$(a_1,\ldots,a_K)'$ and to estimate the causal effect $\beta$.

Following \citet{kang2016} and \citet{windmeijer2019}, consider the following optimization problem with a normalized $\ell_1$ penalty:
\begin{equation}
 \begin{aligned}
 (\hat a,\hat b)\in\arg\min_{a\in\mathbb R^K,\, b\in\mathbb R}
 \bigg\{&
  (\hat\Gamma-\hat\gamma b-a)'\hat Q(\hat\Gamma-\hat\gamma b-a)
  +\lambda_n\sum_{k=1}^K\frac{|a_k|}{\hat\psi_k}\bigg\}.
 \end{aligned}
 \label{eq:lassoprob}
\end{equation}
Here $n$ is the sample size, $\lambda_n$ is a positive penalty parameter,
and the $\hat\psi_k$ are nonnegative penalty denominators that may be
chosen or estimated by the researcher. In the case of \citet{kang2016},
$\hat\psi_k=1$ for each $k$.
If $\hat\psi_k=0$ we take $|a_k|/\hat\psi_k$ to be zero when $a_k=0$
and infinity otherwise, which ensures 
$\hat a_k=0$.

When effects are heterogeneous, there need not exist coefficients $\beta$
and $\{a_k\}_{k=1}^K$ such that \eqref{eq:sparse} holds and $a_k=0$ for
each valid residualized instrument that satisfies first-stage monotonicity.
A common coefficient makes $\Gamma_k-\gamma_k\beta$ vanish for all such
instruments only if their partial IV coefficients agree. We provide conditions
under which, in large samples, $\hat b$ recovers a weighted average of
causal effects.

The results below involve `weighted medians'. A weighted median of $r_1,\ldots,r_K$ with weights $\omega_k\ge0$,
$\sum_k\omega_k=1$, is any $b$ satisfying
\[
  \sum_{k:\,r_k<b}\omega_k\le\tfrac12,\qquad
  \sum_{k:\,r_k>b}\omega_k\le\tfrac12.
\]
These are exactly the minimizers of $\sum_k\omega_k|r_k-b|$.
When $\omega_k=1/K$ for each $k$, this coincides with the usual notion
of a median. The weighted median need not be unique.

We distinguish between two cases that depend on the behavior of the
scalars $\{\hat\psi_k\}_{k=1}^K$. The first case assumes these all
converge in probability to strictly positive constants. The second
allows one or more denominators to converge in probability to zero when
the corresponding IV coefficients coincide. These denominators may also
be exactly zero in finite samples.

\begin{theorem}\label{thm:lasso}
Suppose $K$ is fixed, $Q$ is positive definite, and $\gamma_k\ne0$ for
every $k$. Let $\hat Q,\hat\Gamma,\hat\gamma$ converge in probability
to their population counterparts and let $\lambda_n>0$ converge in
probability to zero. Take any minimizer in \eqref{eq:lassoprob}.

\textbf{Case 1.} Suppose $\hat\psi_k\xrightarrow{p}\psi_k>0$ for
every $k$. Let $M$ be the set of weighted medians of the $r_k$ with
weights proportional to $|\gamma_k|/\psi_k$. Then
$\inf_{b\in M}|\hat b-b|\xrightarrow{p}0$. If $M$ is a singleton,
$\hat b$ converges in probability to its unique member.

\textbf{Case 2.} Suppose $\hat\psi_k\xrightarrow{p}0$ for $k$ in a nonempty
set $J$, and $\hat\psi_k\xrightarrow{p}\psi_k>0$ for $k\notin J$.
Suppose $r_k=m$ for all $k\in J$. Then $\hat b\xrightarrow{p}m$.

In either case, $\hat{a}_k\to^p0$ if and only if $\hat{b}\to^p r_k$.
\end{theorem}

In Case 1, for the ordinary Lasso, the weights in the weighted median are proportional to $|\gamma_k|$. This gives greater weight to stronger instruments
(that is, those with larger absolute first-stage coefficients). When instruments differ in strength, this weighted median may not be an unweighted median, and so (by Theorem 1.3) the Lasso approach may not converge in probability to a positively weighted average of causal effects, even when strictly more than half of IVs are valid and monotone. Section~\ref{sec:examples} provides a worked example in which a strict majority of instruments are valid and monotone but the unique limiting
weighted median lies below every individual effect. Alternative assumptions can ensure that the weighted median is in fact a weighted average of causal effects, for example \citet{bowden2016} assume that a majority of the identifying \textit{information} comes from valid IVs. We provide a counterpart, Theorem A.1, to Theorem 1.1 that applies for weighted medians in the appendix.

\citet{windmeijer2019} use the adaptive Lasso of \citet{zou2006} with
\[
 \hat\psi_k=|\hat\Gamma_k-\hat\gamma_k\hat r_{\mathrm{med}}|^\upsilon,
 \qquad \upsilon>0,
\]
where $\hat r_{\mathrm{med}}$ is a median of the estimated partial IV coefficients
$\hat\Gamma_k/\hat\gamma_k$. Write $r_{(j)}$ for the $j$th smallest
population IV coefficient among the $r_k$. For odd $K$ the sample median converges in probability
to $m=r_{((K+1)/2)}$. For even $K$, choosing the lower or upper central
order statistic gives $m=r_{(K/2)}$ or $m=r_{(K/2+1)}$, respectively.
In each case $\hat\psi_k$ converges to zero exactly for the instruments
with $r_k=m$, so Case 2 gives $\hat b\xrightarrow{p}m$ even when several
IV coefficients tie at $m$.
The penalized coefficient thus inherits the pilot's convex causal
interpretation whenever a strict majority of the IVs are valid (after partialling out the other IVs) and monotone.

For even $K$, \citet[Section~5.1]{windmeijer2019} average the two central order statistics of the estimated IV coefficients. When the corresponding
population IV coefficients coincide, Case 2 again applies. When they differ, their
midpoint $m=(r_{(K/2)}+r_{(K/2+1)})/2$ lies strictly between adjacent
coefficients, so every $\hat{\psi}_k$ converges in probability to a strictly positive constant.
Case 1 then gives weights proportional to
\[
 \frac{|\gamma_k|^{1-\upsilon}}{|r_k-m|^\upsilon}.
\]
Section~\ref{sec:examples} shows that this change in median convention
can give a limit outside the range of individual effects.  Section~\ref{sec:examples}
also considers the post-Lasso refit chosen by an overidentification test.

Finally, consider the last statement of Theorem 2.1 which concerns the ability of Lasso-type estimators to select valid instruments. The use of Lasso for IV selection is premised on the idea that a coefficient $\hat{a}_k$ that corresponds to a valid instrument $Z_{k,i}$ should be zero or close to zero in large samples. The theorem states that a coefficient $\hat{a}_k$ converges in probability to zero, if and only if the Lasso or adaptive Lasso estimate $\hat{b}$ converges to the IV coefficient for instrument $k$. Under homogeneous effects $r_k$ is identical and equal to the common causal effect for all valid instruments $Z_{k,i}$ and if a strict majority of IVs are valid, then the adaptive Lasso estimate $\hat{b}$ converges to this common causal effect under weak conditions. Thus in this case, the adaptive Lasso estimate $\hat{a}_k$ converges to zero if and only if $E[\tilde{Z}_{k,i}u_i]=0$ which is satisfied by each valid IV $Z_{k,i}$. This aligns with the selection results in \citet{windmeijer2019}. However, in the heterogeneous case it may be that $r_k\neq r_l$ for every $k\neq l$, even if a strict majority of IVs are valid and monotone. In that case, under the conditions of the theorem Lasso approaches will select at most one instrument (that is, at most one $\hat{a}_k$ converges to zero). Moreover, when the adaptive Lasso estimate $\hat{b}$ converges to a central order statistic, and thus recovers a weighted average causal effect under the stated conditions, there is no guarantee that this order statistic corresponds to a valid instrument. Thus the adaptive Lasso may succeed in consistently estimating a causal quantity but at the same time fail to select a valid instrument.

\section{A Worked Example}\label{sec:examples}

In order to demonstrate potential failures of IV selection methods discussed in the previous sections, we examine these using a single worked example. Consider eight mutually independent instruments $Z_{1,i},\ldots,Z_{8,i}$,
each of which is Bernoulli with probability of success $1/2$. Independently of the instruments, suppose each
individual draws a type $T_i\in\{1,\ldots,8\}$ with probability $p_j$ of taking the $j$th type. An individual of type $j$ takes treatment if and only if
$Z_{j,i}=1$, and so $X_i=Z_{T_i,i}$. Let $b_j$ denote the treatment effect for
type $j$, so that $\beta_i=b_{T_i}$, and let the potential outcome under counterfactual treatment level $x$ and instrument levels $z$ be
\[
 Y_i(x,z)=b_{T_i}x-\frac{15}{4}z_1-\frac{21}{4}z_2-6z_3,
 \qquad Y_i=Y_i(X_i,Z_i).
\]
Changing instrument $j$ from zero to one increases treatment by $\mathbf{1}\{T_i=j\}$, so all eight instruments satisfy first-stage monotonicity. Note that instruments 1--3
violate the exclusion restriction because they directly impact $Y_i$. The other five IVs are
valid. The table below provides the values we use for $p_j$ and for the treatment effect $b_j$, as well as the corresponding population IV coefficients.

\begin{center}
\begin{tabular}{lrrrrrrrr}
\toprule
Instrument $j$ & 1 & 2 & 3 & 4 & 5 & 6 & 7 & 8\\
\midrule
Type probability $p_j$ & $1/4$ & $1/4$ & $1/4$ & $1/20$ & $1/20$ & $1/20$ & $1/20$ & $1/20$\\
Treatment effect $b_j$ & 14 & 20 & 23 & 18 & 22 & 24 & 25 & 26\\
IV coefficient $s_j=r_j$ & $-1$ & $-1$ & $-1$ & 18 & 22 & 24 & 25 & 26\\
\bottomrule
\end{tabular}
\end{center}

Because the instruments are independent, the marginal coefficients $s_j$ and partial IV coefficients $r_j$ coincide.
The median set is $[18,22]$. Every median, including the
midpoint $20$, is a convex combination of the coefficients $18$ and $22$ for instruments 4 and 5.
In this example, the midpoint is also both the mean and median of the individual treatment effects, which range from $14$ to $26$.

Below we show that plurality voting, ordinary Lasso, adaptive Lasso with the midpoint pilot,
and both Andrews--Hansen refit methods suggested by  \citet[Section~5.2]{windmeijer2019}, all converge to $-1$ even though every
individual treatment effect is positive.

\paragraph{Plurality voting.}
Under the voting rule of \citet{guo2018}, each of the first three
instruments receives three votes because their IV coefficients all equal $-1$.
Each remaining instrument receives one vote. No instrument receives a
majority, and the first three form the unique largest group. To see the
sample implication, consider i.i.d.\ draws with $K$ fixed. All first
stages are nonzero. For candidate $j$, the population discrepancy for
instrument $k$ is $\Gamma_k-r_j\gamma_k=\gamma_k(r_k-r_j)$.
With the fixed-$K$ thresholds of \citet[eqs.~(5)--(7)]{guo2018}, which shrink at order $\sqrt{\log(n)/n}$ and dominate $n^{-1/2}$ sampling error, instruments with the same population IV coefficient vote for each other and
those with different coefficients do not, with probability tending to one. The resulting IV
refit converges to $-1$, since $\Gamma_j=-\gamma_j$ for each of the three selected instruments.

\paragraph{Ordinary and adaptive Lasso.}
For the ordinary Lasso in \eqref{eq:lassoprob}, the three IV coefficients equal to $-1$
carry total weight $3/4$ because the weights are proportional to
$|\gamma_j|=p_j$. The unique limiting weighted median is therefore $-1$.
For the adaptive Lasso, take $\upsilon=1/4$ and use the midpoint pilot.
It converges to $20$, which differs from all eight IV coefficients. Theorem~\ref{thm:lasso}
then gives weights proportional to $p_j^{3/4}/|r_j-20|^{1/4}$. The unnormalized weight
on the three coefficients at $-1$ is $3(1/4)^{3/4}/21^{1/4}\approx 0.4955$.
The total on the five coefficients for valid instruments is
\[
  \left(\frac{1}{20}\right)^{3/4}
  \left(\frac{2}{2^{1/4}}+\frac{1}{4^{1/4}}+\frac{1}{5^{1/4}}+\frac{1}{6^{1/4}}\right)
  \approx 0.3909.
\]
Since $0.3909<0.4955$, the adaptive estimate converges to $-1$, although the pilot
itself converges to the average treatment effect. If the pilot uses the lower
or upper central order statistic, the adaptive estimate instead converges
to $18$ or $22$, respectively.

\paragraph{The Andrews--Hansen stopping rule.}
Finally, \citet[Section~5.2]{windmeijer2019} suggest refitting the models on the Lasso path,
using instruments with $\hat a_j=0$ as excluded instruments and including
the others as controls. Among the models that pass Hansen's $J$-test,
they choose the one with the most overidentifying restrictions. In this
example, the rule retains exactly the three invalid instruments with
probability tending to one, for both ordinary Lasso and adaptive Lasso
with the midpoint pilot.

To see that this model occurs on each path, fix a sufficiently small
$\lambda>0$ in the population version of \eqref{eq:lassoprob} and
set $a_1=a_2=a_3=0$. Since $Q=I_8/4$, the first-order conditions for
$b$ and the five remaining coefficients give
\[
 b=-1+\frac{2\lambda}{3\gamma_1^2}\sum_{j=4}^8\frac{\gamma_j}{\psi_j},
 \qquad
 a_j=\gamma_j(r_j-b)-\frac{2\lambda}{\psi_j},\quad j=4,\ldots,8.
\]
These five $a_j$ are positive for small $\lambda$ because the corresponding IV coefficients $r_j$
all exceed $-1$. For the first three instruments, $\gamma_j$ and $\psi_j$
are identical within the group. The optimality inequality at zero,
$\gamma_1|b+1|\leq 2\lambda/\psi_1$, holds strictly when
$\sum_{j=4}^8\gamma_j/\psi_j<3\gamma_1/\psi_1$. This is precisely the
weight comparison above, $1/4<3/4$ for ordinary Lasso and $0.3909<0.4955$
for adaptive Lasso.\footnote{The inequality also holds if the projected
Lasso columns are standardized as in \citet[Section~5.1]{windmeijer2019}.
Up to a common factor, this multiplies each penalty weight by
$(1-\gamma_j^2/\sum_{\ell=1}^8\gamma_\ell^2)^{1/2}$, which equals
$\sqrt{11/16}$ for instruments 1--3 and $\sqrt{79/80}$ for instruments
4--8. Both comparisons remain strict.}
With the first three coefficients fixed at zero, the quadratic term has
full rank in the remaining parameters. The restricted solution is
therefore continuous in the sample moments and penalty weights. The
strict inequalities then hold in the sample with probability tending
to one, giving the same five nonzero coefficients at this fixed penalty.

The three retained instruments agree at $b=-1$, so their refitted
$J$-statistic is $O_p(1)$. Every other set retaining at least three
instruments contains two distinct population IV coefficients. Its moment restrictions cannot
hold at any common $b$, so its $J$-statistic divided by $n$ converges
to a positive constant. The critical values in \citet[eq.~(25)]{windmeijer2019}
diverge and are $o(n)$. Since there are finitely many models, the rule
selects instruments 1--3 with probability tending to one, and the
post-Lasso 2SLS estimate converges to $-1$.

\pdfbookmark[1]{\refname}{references}
\bibliographystyle{abbrvnat}
\bibliography{medianIVnote2}

\appendix
\section{Proofs}\label{sec:proofs}

\begin{proof}[Proof of Theorem~\ref{thm:median}]
To see this, note that $L=|\mathcal V|>\lfloor K/2\rfloor$
and so there are strictly fewer than $L$ elements of $\{s_{k}\}_{k=1}^{K}$
strictly below $s_{(\lfloor K/2\rfloor+1)}$. Therefore there must
be some $v\in\mathcal{V}$ so that $s_{(\lfloor K/2\rfloor+1)}\leq s_{v}$.
Similarly, there must be some $v'\in\mathcal{V}$ so that $s_{v'}\leq s_{(\lceil K/2\rceil)}$.
So for any median $s_{\text{med}}\in[s_{(\lceil K/2\rceil)},s_{(\lfloor K/2\rfloor+1)}]$
(this element is unique and equal to $s_{((K+1)/2)}$ when $K$ is odd),
we have $s_{v'}\leq s_{\text{med}}\leq s_{v}$. But then there must
be some $\alpha\in[0,1]$ so that $s_{\text{med}}=\alpha s_{v'}+(1-\alpha)s_{v}$
and so because $v$ and $v'$ are valid and satisfy monotonicity,
\[
\alpha s_{v'}+(1-\alpha)s_{v}=E\bigg[\bigg(\alpha\frac{E[\pi_{v',i}|\beta_{i}]}{E[\pi_{v',i}]}+(1-\alpha)\frac{E[\pi_{v,i}|\beta_{i}]}{E[\pi_{v,i}]}\bigg)\beta_{i}\bigg].
\]
Note that for each $i$, $w_{i}:=\alpha\frac{E[\pi_{v',i}|\beta_{i}]}{E[\pi_{v',i}]}+(1-\alpha)\frac{E[\pi_{v,i}|\beta_{i}]}{E[\pi_{v,i}]}$
is almost surely nonnegative and $E[w_{i}]=1$. So we see that $s_{\text{med}}$
is a convex weighted average of causal effects.
\end{proof}

\begin{proof}[Proof of Theorem~\ref{thm:set}]
By supposition $\mathcal{V}$ contains at least $L$ elements. Because
there are at most $L-1$ elements of $\{s_{k}\}_{k=1}^{K}$ that are strictly
less than $s_{(L)}$, it follows that there is some $v\in\mathcal{V}$
with $s_{(L)}\leq s_{v}$, and by similar reasoning there is some
$v'\in\mathcal{V}$ with $s_{v'}\leq s_{(K-L+1)}$. If either $s_{v}$ or
$s_{v'}$ is in $[s_{(L)},s_{(K-L+1)}]$ then we are done. If not, then
we must have $s_{v'}<s_{(L)}$ and $s_{(K-L+1)}<s_{v}$, in which case
for any $s\in[s_{(L)},s_{(K-L+1)}]$ there is an $\alpha\in(0,1)$ so
that $s=\alpha s_{v}+(1-\alpha)s_{v'}$. Since $s_{v}$ and $s_{v'}$
are positively weighted averages of causal effects, we then have that
$s$ is a positively weighted average of causal effects.
\end{proof}

\begin{proof}[Proof of Theorem~\ref{thm:converse}]
Fix the population IV coefficients $s_1,\ldots,s_K$. Draw the instruments independently as
Bernoulli$(1/2)$ and, independently of them, draw a type $T_i$ with
$\Pr(T_i=k)=p_k>0$ for each $k$. Take $X_i=Z_{T_i,i}$ and
$Y_i=s_{T_i}Z_{T_i,i}$. Then
\[
  \operatorname{Cov}(X_i,Z_{k,i})=p_k/4,\qquad
  \operatorname{Cov}(Y_i,Z_{k,i})=p_ks_k/4.
\]
This fixes the observable distribution for every choice of $s$.

If $s<s_{(\lceil K/2\rceil)}$, let $S$ index the $\lfloor K/2\rfloor+1$
largest IV coefficients. If $s>s_{(\lfloor K/2\rfloor+1)}$, let $S$ index
the $\lfloor K/2\rfloor+1$ smallest. In either case $S$ is a strict
majority and all its coefficients lie strictly on the same side of $s$.
Set $b_k=s_k$ for $k\in S$ and set
$b_k=\min_{j\in S}s_j$ otherwise. For each treatment $x\in\{0,1\}$ and
instrument vector $z$, specify the potential treatment and outcome by
\[
   X_i(z)=z_{T_i},\qquad
   Y_i(x,z)=b_{T_i}x+(s_{T_i}-b_{T_i})z_{T_i}.
\]
The individual effect is $\beta_i=b_{T_i}$. At the realized treatment,
$Y_i(X_i(z),z)=s_{T_i}z_{T_i}$ for every type and every $z$.
Consequently all choices of $S$ give exactly the observable distribution
just specified.

Changing $z_k$ from zero to one increases treatment by
$\pi_{k,i}=\mathbf{1}\{T_i=k\}$. For $k\in S$ there is no direct effect
of $z_k$ on the outcome. For type $k$ its direct coefficient vanishes, and
for every other type the direct term uses a different instrument. In
particular, $u_i=(s_{T_i}-b_{T_i})Z_{T_i,i}$ and
$\epsilon_{k,i}=\mathbf{1}\{T_i\ne k\}Z_{T_i,i}$ depend only on $T_i$
and instruments other than $Z_{k,i}$ for such $k$. Independence of the
draws verifies validity. Thus all instruments in $S$ are valid and monotone. Each individual
effect $b_{T_i}$ equals one of the IV coefficients in $S$, so every
effect lies strictly on the same side of $s$.
\end{proof}

\begin{proof}[Proof of Theorem~\ref{thm:lasso}]
\enlargethispage{1.5\baselineskip}
\addtolength{\abovedisplayskip}{-2pt}\addtolength{\belowdisplayskip}{-2pt}
Work on the event that all $\hat{\gamma}_k$ are nonzero
and all denominators with positive limits are positive, which has
probability tending to one.

First, in Case 1 let $k^{*}$ be any index and consider setting $b=\hat{\Gamma}_{k^{*}}/\hat{\gamma}_{k^{*}}$,
$a_{k^{*}}=0$, and $a_{k}=\hat{\Gamma}_{k}-\hat{\gamma}_{k}\hat{\Gamma}_{k^{*}}/\hat{\gamma}_{k^{*}}$
for all $k\neq k^{*}$. Then the objective on the RHS of \eqref{eq:lassoprob}
is equal to 
\[
\lambda_{n}\sum_{k\neq k^{*}}\frac{|\hat{\Gamma}_{k}-\hat{\gamma}_{k}\hat{\Gamma}_{k^{*}}/\hat{\gamma}_{k^{*}}|}{\hat{\psi}_{k}}.
\]
Because $\lambda_n\to^{p}0$, $\hat{\Gamma}_{k}\to^{p}\Gamma_{k}$,
$\hat{\gamma}_{k}\to^{p}\gamma_{k}\neq0$ for $k=1,...,K$, and for
$k\neq k^{*}$, $\hat{\psi}_{k}\to^{p}\psi_{k}>0$, the expression above
converges in probability to zero. In Case 2, set $b=m$, $a_k=0$ for $k\in J$,
and $a_k=\hat\Gamma_k-\hat\gamma_k m$ for $k\notin J$. The quadratic term
converges in probability to zero because $\Gamma_k=\gamma_k m$ for $k\in J$,
and the penalty converges in probability to zero because the denominators
off $J$ have positive limits and $\lambda_n\to^p0$. As such, in either
case we must have
\begin{equation}
\min_{a\in\mathbb{R}^{K},b\in\mathbb{R}}(\hat{\Gamma}-\hat{\gamma}b-a)'\hat{Q}(\hat{\Gamma}-\hat{\gamma}b-a)+\lambda_{n}\sum_{k=1}^{K}\frac{|a_{k}|}{\hat{\psi}_{k}}\to^{p}0.\label{eq:tozero-1}
\end{equation}
Now, reparameterize the optimization problem by letting $h=a+\hat{\gamma}b$
so that $a_{k}=h_{k}-\hat{\gamma}_{k}b$. Then letting $\hat{h}=\hat{a}+\hat{\gamma}\hat{b}$
we see that
\begin{equation}
\hat{h},\hat{b}\in\arg\min_{h\in\mathbb{R}^{K},b\in\mathbb{R}}(\hat{\Gamma}-h)'\hat{Q}(\hat{\Gamma}-h)+\lambda_{n}\sum_{k=1}^{K}\frac{|h_{k}-\hat{\gamma}_{k}b|}{\hat{\psi}_{k}}.\label{eq:lss2-1}
\end{equation}
By \eqref{eq:tozero-1}, and because the penalty term in \eqref{eq:lss2-1}
is weakly positive, we must have
\[
(\hat{\Gamma}-\hat{h})'\hat{Q}(\hat{\Gamma}-\hat{h})\to^{p}0.
\]
Because $\hat{Q}\to^{p}Q$ which is strictly positive definite, the
above implies $\hat{\Gamma}-\hat{h}\to^{p}0$ and then by $\hat{\Gamma}\to^{p}\Gamma$
we see that $\hat{h}\to^{p}\Gamma$. Now, consider that only the penalty
term in \eqref{eq:lss2-1} depends on $b$ and so we have
\[
\hat{b}\in\arg\min_{b\in\mathbb{R}}\sum_{k=1}^{K}\frac{|\hat{h}_{k}-\hat{\gamma}_{k}b|}{\hat{\psi}_{k}}.
\]
Recall that $\hat{\gamma}\to^{p}\gamma$. We already established
that $\hat{h}\to^{p}\Gamma$, and in Case 1 we have $\frac{1}{\hat{\psi}_{k}}\to^{p}\frac{1}{\psi_{k}}$,
so we see that for any $b\in\mathbb{R}$,
\[
\sum_{k=1}^{K}\frac{1}{\hat{\psi}_{k}}|\hat{h}_{k}-\hat{\gamma}_{k}b|\to^{p}\sum_{k=1}^{K}\frac{1}{\psi_{k}}|\Gamma_{k}-\gamma_{k}b|=\sum_{k=1}^{K}\frac{|\gamma_{k}|}{\psi_{k}}|r_{k}-b|,
\]
where we have used that $r_{k}=\frac{\Gamma_{k}}{\gamma_{k}}$. Note
that a minimizer $b$ of $\sum_{k=1}^{K}\frac{|\gamma_{k}|}{\psi_{k}}|r_{k}-b|$
is a weighted median of $\{r_{k}\}_{k=1}^{K}$ with weights proportional
to $\{\frac{|\gamma_{k}|}{\psi_{k}}\}_{k=1}^{K}$. Here convergence is uniform in probability on
compact intervals, since $K$ is fixed and the coefficients converge.
Every sample minimizer lies between the smallest and largest values of $\hat h_k/\hat\gamma_k$.
Since $\hat h_k/\hat\gamma_k\to^p r_k$ for each $k$, a fixed compact
interval containing all $r_k$ in its interior contains these minimizers
with probability tending to one. The first
result then follows by the Maximum Theorem.

Next consider Case 2. If $\hat\psi_k=0$ for some $k$, then $k\in J$ on
the event considered above and we must have $\hat a_k=0$, so that
$\hat b=\hat h_k/\hat\gamma_k$. Otherwise $\hat b$ is a weighted median
of the values $\hat h_k/\hat\gamma_k$ with weights proportional to
$|\hat\gamma_k|/\hat\psi_k$. Since the denominators converge to zero on
$J$ and to positive limits off $J$, with probability tending to one either
a denominator is zero or $J$ carries more than half the total weight.
Thus $\hat b$ lies between the smallest and largest of these values for $k\in J$
with probability tending to one. Since $\hat h_k/\hat\gamma_k\to^p m$
for every $k\in J$, we have $\hat b\to^p m$.
In either case, $\hat b+\hat a_k/\hat\gamma_k=\hat h_k/\hat\gamma_k\to^p\Gamma_k/\gamma_k=r_k$.
Since $\hat\gamma_k\to^p\gamma_k\ne0$, this gives both directions of the equivalence.
\end{proof}

\begin{theorem}[Weighted Median IV]\label{thm:weighted-median}
\emergencystretch=2em\relax
Let $\omega_1,\ldots,\omega_K$ be nonnegative instrument weights with
$\sum_{k=1}^K\omega_k=1$. Suppose $\sum_{k\in\mathcal V}\omega_k>1/2$,
where $\mathcal V$ indexes the valid and monotone instruments. Let
$s_{\mathrm{med}}$ be any weighted median of the IV coefficients
$s_1,\ldots,s_K$ with these weights. Then $s_{\mathrm{med}}$ is a
positively weighted average of the LATEs for valid and monotone instruments.
In particular, there are nonnegative weights $w_i$ with $E[w_i]=1$ such that
\[
s_{\mathrm{med}}=E[w_i\beta_i].
\]
\end{theorem}

\begin{proof}
To see this, note that the total weight of the IV coefficients strictly
below $s_{\text{med}}$ is at most $1/2$. Because the instruments in
$\mathcal V$ carry strictly more than half the weight, there must be
some $v\in\mathcal{V}$ so that $s_{\text{med}}\leq s_v$.
Similarly, the total weight strictly above $s_{\text{med}}$ is at most
$1/2$, so there must be some $v'\in\mathcal{V}$ so that
$s_{v'}\leq s_{\text{med}}$. Thus $s_{v'}\leq s_{\text{med}}\leq s_v$.
But then there must
be some $\alpha\in[0,1]$ so that $s_{\text{med}}=\alpha s_{v'}+(1-\alpha)s_{v}$
and so because $v$ and $v'$ are valid and satisfy monotonicity,
\[
\alpha s_{v'}+(1-\alpha)s_{v}=E\bigg[\bigg(\alpha\frac{E[\pi_{v',i}|\beta_{i}]}{E[\pi_{v',i}]}+(1-\alpha)\frac{E[\pi_{v,i}|\beta_{i}]}{E[\pi_{v,i}]}\bigg)\beta_{i}\bigg].
\]
Note that for each $i$, $w_{i}:=\alpha\frac{E[\pi_{v',i}|\beta_{i}]}{E[\pi_{v',i}]}+(1-\alpha)\frac{E[\pi_{v,i}|\beta_{i}]}{E[\pi_{v,i}]}$
is almost surely nonnegative and $E[w_{i}]=1$. So we see that $s_{\text{med}}$
is a convex weighted average of causal effects.
\end{proof}

\end{document}